\documentclass[11pt,letterpaper]{article}
\usepackage{amsmath,amssymb,amsthm}
\usepackage{graphicx,caption}
\usepackage[round]{natbib}
\usepackage{bm,xcolor}
\usepackage[pdfusetitle,colorlinks,citecolor=blue,linkcolor=blue,urlcolor=blue,filecolor=blue]{hyperref}
\hypersetup{pdfauthor={Roulan Jiang and Tianying Wang}}
\setcitestyle{authoryear,round}

\newcommand{\suppnumber}[2]{\expandafter\def\csname moqrtref:supp-#1\endcsname{#2}}
\suppnumber{sec:fixed-trho}{S1}
\suppnumber{sec:fixed-trho-limits}{S1.1}
\suppnumber{sec:theta-weighted-score-interpretation}{S3.3}
\suppnumber{sec:theta-definition-validity}{S3.1}
\suppnumber{th:theta-closed-form-minimax}{S3.2}
\suppnumber{sec:theta-closed-form-minimax}{S3.2}
\suppnumber{lem:two-component-weighted-chisq}{S3.15}
\suppnumber{prop:theta-data-dependent-size}{S3.2}
\suppnumber{th:theta-data-dependent-minimax}{S3.3}
\suppnumber{sec:int-validity}{S4}
\suppnumber{ass:int}{1A}
\suppnumber{cor:int-score-limit}{S4.1}
\suppnumber{cor:int-local-score-limit}{S4.2}
\suppnumber{cond:int-kernel}{S4.1}
\suppnumber{thm:int-null-validity}{S4.1}
\suppnumber{rem:int-working-gp-scale}{S2}
\suppnumber{sec:truncated-minimax}{S2}
\suppnumber{sec:supp_type1error}{S5.1}
\suppnumber{sec:supp_power_nongaussian}{S5.2}
\suppnumber{sec:supp_power_gp}{S5.3}
\suppnumber{sec:supp_additional_gwas}{S6.1}
\suppnumber{sec:empirical-kernel}{S6.2}

\AddToHook{begindocument/end}{%
  \NewCommandCopy{\moqrtref}{\ref}%
  \RenewDocumentCommand{\ref}{s m}{%
    \ifcsname moqrtref:#2\endcsname
      \textcolor{blue}{\csname moqrtref:#2\endcsname}%
    \else
      \IfBooleanTF{#1}{\moqrtref*{#2}}{\moqrtref{#2}}%
    \fi}%
}

\newtheorem{theorem}{Theorem}
\newtheorem{proposition}{Proposition}
\newtheorem{assumption}{Assumption}

\title{Minimax-Optimal Quantile Rank-Score Test\\Across Multiple Quantiles}
\author{
\href{https://orcid.org/0000-0003-4156-8447}{\textcolor{black}{Roulan Jiang}}\\
Department of Statistics and Data Science, Tsinghua University\\[0.4em]
\href{https://orcid.org/0000-0002-2826-5364}{\textcolor{black}{Tianying Wang}}%
\thanks{Correspondence to: Tianying Wang
(\href{mailto:Tianying.Wang@colostate.edu}{\textcolor{black}{Tianying.Wang@colostate.edu}}).}\\
Department of Statistics, Colorado State University
}
\date{}

\begin{document}
\maketitle
\thispagestyle{empty}
\baselineskip=20pt

\begin{abstract}
Large biobanks enable studies of genetic effects across the phenotype distribution, including associations that are weak or absent at the mean. However, combining evidence across quantiles requires balancing sensitivity to common shifts and tail contrasts when the effect pattern is unknown.
We propose the minimax-optimal quantile rank-score test, which achieves this balance by minimising worst-case asymptotic power loss over a working family of local alternatives. This family spans varying signal strength and effect homogeneity, with power loss for each alternative measured relative to an oracle test with optimal weighted-average power.
Under a population orthogonality condition, the minimax problem reduces to a one-parameter formulation. The minimax power loss over the working family is then determined by the two pure effect patterns corresponding to a common shift and a tail contrast.
Balancing these two cases yields a closed-form minimax rule, avoiding a numerical search over signal strength and homogeneity. Simulation studies demonstrate calibration and robust power across location, scale, and dominance alternatives. Analyses of 373{,}143 UK Biobank participants further show that the proposed test identifies associations missed by quantile-based methods while remaining sensitive to signals supported by linear regression.
\end{abstract}


\pagestyle{plain}
\allowdisplaybreaks

\section{Introduction}\label{sec:introduction}
Large biobanks make it possible to study how genetic variants influence different parts of a quantitative trait distribution \citep{wang2024genome,wang2025computational}.
Conventional genome-wide association studies (GWAS) primarily test associations with trait means and have identified many single-nucleotide polymorphisms (SNPs) associated with complex traits and diseases \citep{tam2019benefits,uffelmann2021genome}.
Beyond these mean effects, genetic variants can also influence trait variability, as illustrated by the FTO association and subsequent quantile-based studies \citep{yang2012fto,williams2012quantile,ivarsdottir2017effect,pozarickij2019quantile}.
Variants with such effects are termed variance-quantitative-trait loci (vQTLs) \citep{pare2010use,brown2014genetic}.
These effects may reflect gene-regulatory mechanisms, gene-gene or gene-environment interactions, or residual population stratification \citep{westerman2022variance,boye2024genotype}.
Such distributional changes matter for detection: opposing effects in different parts of the trait distribution can yield a weak mean association despite substantial effects.

\begin{figure}[!htp]
    \centering
    \includegraphics[width=0.95\linewidth]{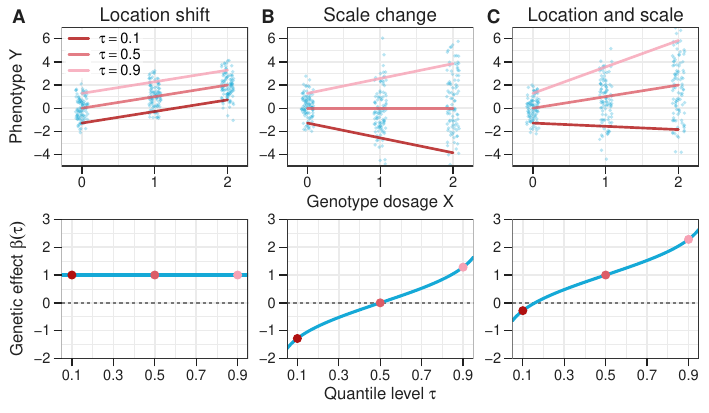}
    \caption{Location-scale effects: location (A), scale (B), and both (C). Upper plots show simulated data and conditional quantiles at $\tau=0.1,0.5,0.9$; lower plots show quantile effects.}
    \label{fig:location_scale_effects}
\end{figure}

To characterise these distributional associations, quantile regression (QR) describes effects at different points of the conditional response distribution \citep{koenker1978regression}.
For example, applications to UK Biobank traits have demonstrated its ability to identify and characterise heterogeneous genetic associations \citep{wang2024genome}.
For such genome-wide analyses, Regenie.QRS also accommodates genetic structure through computationally efficient whole-genome quantile regression \citep{wang2025computational}.
To see why combining the resulting quantile evidence requires care, consider the location-scale examples in Figure~\ref{fig:location_scale_effects}.
A location shift produces a common effect across quantiles (panel A), whereas a scale change produces effects with opposite signs in the lower and upper tails (panel B).
The two patterns can also occur together (panel C).
Because their relative contributions are unknown when testing a variant, the aggregation rule must balance sensitivity to the two patterns.

Existing association tests address this aggregation problem in several ways.
Representative examples include the composite rank-score test QRank \citep{song2017qrank}, the quantile rank score process test iQRAT \citep{wang2022integrated}, and the quantile-integral model QUAIL \citep{miao2022quantile}.
These procedures aggregate rank scores or quantile coefficients to detect associations that may be weak in a mean-based analysis.
Another approach aggregates the $p$-values from separate quantile levels using the Cauchy combination test (CCT) \citep{liu2020cauchy}, as in the genome-wide analysis of \citet{wang2024genome}.
Focusing on location and scale changes, qJLS tests them jointly using regression rank scores \citep{kim2025robust}.
However, different aggregation rules can favour different effect patterns.
For example, QRank can be powerful for crossing effects but lose power when effects are nearly constant across quantiles \citep{song2017qrank}. 
The resulting trade-off raises the question of how to combine evidence across quantiles when the signal strength and quantile-effect pattern are unknown and can affect the relative power of different aggregation rules. 
 
We address this question with a minimax quantile rank-score test that balances power across a specified family of effect patterns. 
For this purpose, we extend the oracle power-loss criterion of \citet{liu2022minimax}, developed for unknown signal strength, to a working family indexed by both signal strength and effect homogeneity.
This family is represented by a Gaussian process combining a homogeneous location-shift direction with a heterogeneous tail-contrast direction. For each parameter pair, the process specifies a working distribution over local alternatives and an oracle test with optimal asymptotic weighted-average power. 
We consider the oracle tests obtained by varying these two parameters as candidates. A candidate test's risk is its loss in weighted-average power relative to the oracle for the working alternative, and the minimax choice minimises the largest risk over both parameters.

The resulting minimax choice has a closed form under a population orthogonality condition. For example, this condition holds in the common setting of a quantile grid symmetric about the median and a symmetric error distribution. Under this condition, the original two-parameter test family reduces asymptotically to a one-parameter family, with two weighted rank scores that coincide with the optimal projections for common-shift and tail-contrast effects, respectively. Balancing the maximal losses along these two pure-effect boundaries yields the minimax rule over the full working family. This rule gives equal weight to the squares of the two scores after standardising each to unit null variance, avoiding a numerical search over signal strength and homogeneity. We call the resulting procedure the minimax-optimal quantile rank-score test (MOQRT).

The residual rank-based inverse normal transformation (INT), commonly used in genetic association studies \citep{mccaw2020operating}, provides an implementation of this closed-form rule on a symmetric quantile grid. Since residualisation and empirical ranking induce dependence among the transformed responses, we establish the validity of this implementation through asymptotic rank-score equivalence and consistent density estimation. The procedure is computationally simple, requiring only basic matrix operations after fitting the null quantile regressions. We assess its finite-sample calibration and power across location, scale, and dominance settings, including alternatives that depart from the working basis. In analyses of three quantitative traits in 373{,}143 UK Biobank participants, MOQRT detects associations with varying quantile effects while remaining sensitive to nearly homogeneous signals supported by linear regression.

The remainder of the manuscript is organised as follows. Section~\ref{sec:background} introduces the statistical setting, rank scores, and local alternatives. Section~\ref{sec:method} presents MOQRT, including its theoretical properties. Section~\ref{sec:sim} reports simulation results, and Section~\ref{sec:app} applies MOQRT to UK Biobank data. We conclude in Section~\ref{sec:discussion}. Detailed proofs and additional results are deferred to the Supplementary Material.

\section{Statistical setting and rank scores} \label{sec:background}

For subject $i = 1,2,\ldots,n$, let $Y_i$ be the response (e.g., a trait), $X_i$ be the genotype of a biallelic variant coded additively, and $\boldsymbol{Z}_i\in\mathbb R^{p}$ be a vector of covariates including the intercept. 
Stacking across subjects yields $\boldsymbol X=(X_1,\ldots,X_n)^\top$ and the $n\times p$ matrix $\boldsymbol Z$ with $i$th row $\boldsymbol Z_i^\top$. Denote by $Q_{Y_i}(\tau\mid X_i,\boldsymbol{Z}_i)$ the conditional $\tau$-quantile of $Y_i$ and write
$
Q_{Y_i}(\tau\mid X_i,\boldsymbol{Z}_i)=\beta(\tau)X_i+\boldsymbol{Z}_i^\top\boldsymbol{\alpha}(\tau),
$
where $\beta(\tau)$ and $\boldsymbol{\alpha}(\tau)$ are quantile coefficients. Consider a fixed set of $L\geq2$ distinct quantile levels $0<\tau_1<\tau_2<\cdots<\tau_L<1$ and test whether the genotype coefficients at these quantile levels are simultaneously zero, i.e. $H_0:\boldsymbol{\beta}=\boldsymbol{0}$, where $\boldsymbol{\beta}=(\beta(\tau_1),\ldots,\beta(\tau_L))^\top$.

Define the \emph{rank-score function} $\varphi_{\tau}(u)=\tau-I(u<0)$, where $I(\cdot)$ is the indicator function. Fit the null model $\beta(\tau)=0$ by QR of the responses $Y_i$ on $\boldsymbol Z_i$ to obtain $\hat{\boldsymbol\alpha}(\tau)$ and residuals $\hat\varepsilon_i(\tau)=Y_i-\boldsymbol{Z}_i^\top\hat{\boldsymbol\alpha}(\tau)$. Let $\boldsymbol{X}^*=\boldsymbol{X}-\boldsymbol{Z}(\boldsymbol{Z}^{\top}\boldsymbol{Z})^{-1}\boldsymbol{Z}^{\top}\boldsymbol{X}$ be the residualised genotype vector, with $X_i^*$ its $i$th entry, and set $Q_n=n^{-1}\boldsymbol{X}^{*\top}\boldsymbol{X}^*$. Following \citet{gutenbrunner1993tests}, the rank-score statistic is
\begin{equation*}
S_{n,\tau}=\frac1{\sqrt n}\sum_{i=1}^n\varphi_{\tau}\bigl(\hat\varepsilon_i(\tau)\bigr)X_i^*, \qquad
T_{\tau}=\frac{S_{n,\tau}^{2}}{\tau(1-\tau)Q_n}.
\end{equation*}
\citet{song2017qrank} extended this construction to multiple quantile levels through the composite rank-score test QRank, with statistic
$
T_{\mathrm{QRank}}=Q_n^{-1}\boldsymbol{S}_n^{\top}\boldsymbol{V}^{-1}\boldsymbol{S}_n,
$
where $\boldsymbol{S}_n=(S_{n,\tau_1},\ldots,S_{n,\tau_L})^\top$ and $\boldsymbol{V}$ is the covariance matrix of scores with elements $v_{jk}=\min(\tau_j,\tau_k)-\tau_j\tau_k$ for $j,k\in\{1,\ldots,L\}$.

For the asymptotic analysis, we condition on the design and take $p$ and $L$ to be fixed. Under $H_0$, we adopt the common-error model
$
Y_i=\boldsymbol Z_i^\top\boldsymbol\alpha_0+\varepsilon_i
$
for some $\boldsymbol\alpha_0\in\mathbb R^p$, where $\varepsilon_i$, $i=1,\ldots,n$, are i.i.d. with distribution $F_\varepsilon$. In the conditional quantile model above, $F_\varepsilon^{-1}(\tau)$ is absorbed into the intercept component of $\boldsymbol\alpha(\tau)$. Let $\boldsymbol W=(\boldsymbol Z,\boldsymbol X)$ be the $n\times(p+1)$ design matrix, with rows $\boldsymbol w_i^\top$ and $\boldsymbol w_i=(\boldsymbol Z_i^\top,X_i)^\top$, and define $\boldsymbol G_n=n^{-1}\boldsymbol W^\top\boldsymbol W$. For the finite quantile grid, define $\boldsymbol d=(d_1,\ldots,d_L)^\top$ with $d_\ell=f_\varepsilon\{F_\varepsilon^{-1}(\tau_\ell)\}$, and let $\boldsymbol d_n=(d_{n,1},\ldots,d_{n,L})^\top$ denote its estimator. We impose the following assumptions.

\begin{assumption}[Rank-score regularity]\label{assump:regularity}
The following conditions hold:
\begin{enumerate}
\item[(a)] The distribution $F_\varepsilon$ has a continuous Lebesgue density $f_\varepsilon$, which is positive and finite on $\{u:0<F_\varepsilon(u)<1\}$.
\item[(b)] $\max_{1\le i\le n}\|\boldsymbol w_i\|=o(n^{1/2})$.
\item[(c)] $\boldsymbol G_n\to\boldsymbol G$, where $\boldsymbol G$ is positive definite. 
\item[(d)] The density estimator satisfies $\boldsymbol d_n\xrightarrow{p}\boldsymbol d$.
\end{enumerate}
\end{assumption}

The first three conditions are standard regularity conditions for the regression rank-score asymptotics, whereas condition (d) concerns estimation of the density factors that enter the local-alternative analysis below. Under the common-error null model and Assumption~\ref{assump:regularity}(a)--(c), $Q_n\to Q$ for some $Q>0$ and $\boldsymbol S_n\xrightarrow{d}\mathcal N_L(\boldsymbol0,Q\boldsymbol V)$. Consequently, $T_\tau\xrightarrow{d}\chi_1^2$ and $T_{\mathrm{QRank}}\xrightarrow{d}\chi_L^2$ as $n\to\infty$.

To distinguish tests by their large-sample power, we consider local alternatives of order $n^{-1/2}$, for which detection remains nontrivial as the sample size increases. For a fixed vector $\boldsymbol\beta_0=(\beta_0(\tau_1),\ldots,\beta_0(\tau_L))^\top$, consider local sequences whose quantile effects on the selected grid have first-order form $n^{-1/2}\boldsymbol\beta_0$. Section~\ref{supp-sec:fixed-trho} of the Supplementary Material gives an explicit construction of these local sequences and establishes the score limit
\begin{equation}\label{eq:score-limit}
\boldsymbol S_n\xrightarrow{d}\mathcal N_L(Q\boldsymbol D\boldsymbol\beta_0,Q\boldsymbol V).
\end{equation}
The distributions in \eqref{eq:score-limit}, indexed by $\boldsymbol\beta_0$, define the Gaussian experiment used for asymptotic power comparisons, with $\boldsymbol\beta_0=\boldsymbol0$ recovering the null limit. Here $\boldsymbol D=\operatorname{diag}(\boldsymbol d)$ is consistently estimated by $\boldsymbol D_n=\operatorname{diag}(\boldsymbol d_n)$. In practice, each $d_{n,\ell}$ is obtained by kernel density estimation at zero using the fitted null quantile residuals $\hat\varepsilon_i(\tau_\ell)$, following \citet{powell1991estimation}.

\section{Method}\label{sec:method}

\subsection{Working alternatives and test construction} \label{sec:alternative_space}
We construct a family of tests for quantile-effect patterns that combine homogeneous and heterogeneous components, using a working distribution on $\boldsymbol\beta_0$ in the Gaussian experiment \eqref{eq:score-limit}. The idea of describing effects across quantiles through a joint distribution is related to Bayesian quantile regression methods that use priors to model cross-quantile dependence or common features \citep{reich2011bayesian,yang2012bayesian}. We use this distribution to assign weights to local alternatives when comparing the power of the resulting tests, rather than as a prior for posterior inference. To specify this distribution's cross-quantile structure, we use two basis functions that are orthonormal in $L_2(0,1)$, $b_0(\tau)=1$ and $b_1(\tau)=\Phi^{-1}(\tau)$, where $\Phi^{-1}$ is the standard normal quantile function. These functions correspond to the location and scale patterns illustrated in Figure~\ref{fig:location_scale_effects}, with the first representing a common shift and the second a contrast between the lower and upper tails. We combine these two directions through the working covariance kernel 
\begin{equation}\label{eq:cov}
K_{t,\rho}(\tau,\tau')=t\rho b_0(\tau)b_0(\tau')+t(1-\rho)b_1(\tau)b_1(\tau'),
\end{equation}
where $t\in[0,\infty)$ governs the overall signal strength across quantiles, while $\rho\in[0,1]$ regulates the relative contribution of homogeneous and heterogeneous components across quantile levels. 
Equivalently, let $\beta_0(\tau)=B_0b_0(\tau)+B_1b_1(\tau)$, with independent coefficients $B_0\sim\mathcal N(0,t\rho)$ and $B_1\sim\mathcal N\{0,t(1-\rho)\}$. This defines a Gaussian process $\mathcal{GP}(0,K_{t,\rho})$ whose restriction to the fixed quantile grid gives the working distribution on $\boldsymbol\beta_0$.

For each $\boldsymbol\beta_0$ drawn from this working distribution, consider the corresponding local sequence from Section~\ref{sec:background}. 
Integrating the Gaussian score limit \eqref{eq:score-limit} over the working distribution of $\boldsymbol\beta_0$ gives $\boldsymbol S_n$ the marginal limiting distribution $\mathcal N_L(\boldsymbol0,Q\boldsymbol V+tQ^2\boldsymbol D\boldsymbol V_\rho\boldsymbol D)$, where $\boldsymbol V_\rho=\rho\boldsymbol1\boldsymbol1^\top+(1-\rho)\boldsymbol\psi\boldsymbol\psi^\top$, $\boldsymbol1$ is a vector of ones, and $\boldsymbol\psi=(\Phi^{-1}(\tau_1),\ldots,\Phi^{-1}(\tau_L))^\top$. 
For a specified $(t,\rho)$ with $t>0$, the likelihood-ratio test under this marginal Gaussian model leads to the following data-dependent quadratic statistic, with rejection for large values:
\begin{equation*}
T(t,\rho)=Q_n^{-1}\boldsymbol S_n^\top\{\boldsymbol V^{-1}-(\boldsymbol V+tQ_n\boldsymbol D_n\boldsymbol V_\rho\boldsymbol D_n)^{-1}\}\boldsymbol S_n.
\end{equation*}
To describe the limiting distributions, let $\eta_k(t,\rho,t_a,\rho_a)$, $k=1,2$, be the two possibly nonzero eigenvalues of
$$
(\boldsymbol V+t_aQ\boldsymbol D\boldsymbol V_{\rho_a}\boldsymbol D)^{1/2}\{\boldsymbol V^{-1}-(\boldsymbol V+tQ\boldsymbol D\boldsymbol V_\rho\boldsymbol D)^{-1}\}(\boldsymbol V+t_aQ\boldsymbol D\boldsymbol V_{\rho_a}\boldsymbol D)^{1/2},
$$
for $(t_a,\rho_a)\in[0,\infty)\times[0,1]$. Write $\eta_{0,k}(t,\rho)=\eta_k(t,\rho,0,\cdot)$ for the null eigenvalues, and let $\chi^2_{1,1}$ and $\chi^2_{1,2}$ be independent $\chi_1^2$ variables. The following result gives the limiting distributions under the null and the working alternatives described above.

\begin{theorem}[Limiting distributions]\label{th:T_t_rho}
Under Assumption~\ref{assump:regularity} and the common-error model and local sequences described above, for any fixed $(t,\rho)\in(0,\infty)\times[0,1]$, as $n\rightarrow\infty$,
\begin{enumerate}
\item[(a)] Under $H_0$,
$$
T(t,\rho)\xrightarrow{d}\sum_{k=1}^2\eta_{0,k}(t,\rho)\chi^2_{1,k};
$$
\item[(b)] For any fixed $(t_a,\rho_a)\in(0,\infty)\times[0,1]$, under the corresponding mixture induced by $\beta_0(\cdot)\sim\mathcal{GP}(0,K_{t_a,\rho_a})$,
$$
T(t,\rho)\xrightarrow{d}\sum_{k=1}^2\eta_k(t,\rho,t_a,\rho_a)\chi^2_{1,k}.
$$
\end{enumerate}
\end{theorem}

For a significance level $\alpha\in(0,1)$, Theorem~\ref{th:T_t_rho} gives a plug-in critical value by replacing $Q$ and $\boldsymbol D$ in $\eta_{0,k}(t,\rho)$ with $Q_n$ and $\boldsymbol D_n$. Denote these estimated eigenvalues by $\hat\eta_{0,k}(t,\rho)$ and the upper $\alpha$-quantile of $\sum_{k=1}^2\hat\eta_{0,k}(t,\rho)\chi^2_{1,k}$ by $\hat q_\alpha(t,\rho)$. This upper quantile can be obtained numerically from the weighted chi-squared distribution using, for example, the method of \citet{davies1980algorithm}. 

To state the power comparison, let $\mathbb P_{t,\rho}$ denote the working distribution on $\boldsymbol\beta_0$ induced by restricting $\mathcal{GP}(0,K_{t,\rho})$ to the fixed quantile grid. Let $\boldsymbol S_{\boldsymbol\beta_0}$ denote the Gaussian limit of $\boldsymbol S_n$ along the local sequence indexed by $\boldsymbol\beta_0$, so that $\boldsymbol S_{\boldsymbol\beta_0}\sim\mathcal N_L(Q\boldsymbol D\boldsymbol\beta_0,Q\boldsymbol V)$. Let $\mathbb P_{t,\rho}^{(n)}$ denote the finite-sample mixture obtained by integrating the local laws constructed in Section~\ref{supp-sec:fixed-trho-limits} of the Supplementary Material against $\mathbb P_{t,\rho}$. To compare tests in this Gaussian experiment, let $c:\mathbb R^L\to[0,1]$ denote a possibly randomised test. The following proposition identifies the optimal weighted-average power in the Gaussian experiment and shows that the implemented test has the same limiting power.

\begin{proposition}[Weighted-average power optimality]\label{prop:weighted_average_power}
Under the conditions of Theorem~\ref{th:T_t_rho}, fix $(t,\rho)\in(0,\infty)\times[0,1]$. For any such test $c$ satisfying
$
\mathbb E\{c(\boldsymbol S_{\boldsymbol\beta_0})\}\le\alpha
$ when $ \boldsymbol\beta_0=\boldsymbol0,
$
$$
\int \mathbb E\{c(\boldsymbol S_{\boldsymbol\beta_0})\}\,d\mathbb P_{t,\rho}(\boldsymbol\beta_0)
\le
\lim_{n\to\infty}\mathbb P_{t,\rho}^{(n)}
\{T(t,\rho)>\hat q_\alpha(t,\rho)\}.
$$
\end{proposition}

Proposition~\ref{prop:weighted_average_power} applies the Neyman--Pearson lemma to the marginal Gaussian alternative, following the weighted-average power interpretation in \citet{goeman2006testing}. The working distribution $\mathbb P_{t,\rho}$ therefore specifies how local alternatives are weighted in the power criterion, without requiring that every fixed effect be generated from the working process. Different choices of $(t,\rho)$ favour different combinations of signal strength and homogeneity; their uncertainty motivates the minimax selection below.

\subsection{Minimax selection and closed-form solution} \label{sec:MOQRT}

When the signal strength $t$ and effect homogeneity $\rho$ in Proposition~\ref{prop:weighted_average_power} are unknown, we choose a single test by minimising the worst-case loss in weighted-average power relative to the corresponding oracle. Write $(t_c,\rho_c)$ for the candidate test parameter and $(t_a,\rho_a)$ for the working alternative parameter, with subscripts distinguishing the test being evaluated from the alternative under which its power is calculated. The test based on $T(t_a,\rho_a)$ is the corresponding oracle, and the loss in weighted-average power from using $T(t_c,\rho_c)$ defines its risk.

Let $q_\alpha(t,\rho)$ be the upper $\alpha$-quantile of the null limit in Theorem~\ref{th:T_t_rho}; the limiting weighted-average power under the working alternative indexed by $(t_a,\rho_a)$ is
$$
\Psi_{\alpha}(t_c,\rho_c,t_a,\rho_a)
=
\mathbb{P}\left\{
\sum_{k=1}^{2}\eta_k(t_c,\rho_c,t_a,\rho_a)\chi^2_{1,k}
>
q_{\alpha}(t_c,\rho_c)
\right\}.
$$
Following the power-loss criterion of \citet{liu2022minimax}, we define the corresponding risk as
$
R_{\alpha}(t_c,\rho_c,t_a,\rho_a)
=
\Psi_{\alpha}(t_a,\rho_a,t_a,\rho_a)
-
\Psi_{\alpha}(t_c,\rho_c,t_a,\rho_a)$.
The minimax parameter is selected by minimising the worst-case power loss over the working alternative family:
$$
\inf_{(t_c,\rho_c)\in(0,\infty)\times[0,1]}
\sup_{(t_a,\rho_a)\in[0,\infty)\times[0,1]}
R_{\alpha}(t_c,\rho_c,t_a,\rho_a).
$$
At $t_a=0$, both powers are defined by their continuous null limit $\alpha$, so the risk is zero.

Under the population orthogonality condition
$\boldsymbol1^\top\boldsymbol D\boldsymbol V^{-1}\boldsymbol D\boldsymbol\psi=0$, the score projections for a common shift and a tail contrast are uncorrelated in the limiting null experiment. This condition holds, for example, for a quantile grid symmetric about the median and a symmetric error distribution. We can then choose a test by varying the relative weight of the two squared projections. The reduced family is
\begin{equation*}
T(\theta)=Q_n^{-1}\boldsymbol S_n^\top\left\{\theta\boldsymbol v_{1,n}\boldsymbol v_{1,n}^\top+(1-\theta)\boldsymbol v_{2,n}\boldsymbol v_{2,n}^\top\right\}\boldsymbol S_n,
\end{equation*}
where $\boldsymbol v_{1,n}=\boldsymbol V^{-1}\boldsymbol D_n\boldsymbol1$ and $\boldsymbol v_{2,n}=\boldsymbol V^{-1}\boldsymbol D_n\boldsymbol\psi$, with population counterparts $\boldsymbol v_1$ and $\boldsymbol v_2$ obtained by replacing $\boldsymbol D_n$ with $\boldsymbol D$. The projected scores $\boldsymbol v_{1,n}^\top\boldsymbol S_n$ and $\boldsymbol v_{2,n}^\top\boldsymbol S_n$ measure evidence for a common shift and a tail contrast, respectively. As shown in Section~\ref{supp-sec:theta-weighted-score-interpretation}, $\boldsymbol v_1$ and $\boldsymbol v_2$ give the optimal score projections for effects proportional to $\boldsymbol1$ and $\boldsymbol\psi$, respectively.

For $\theta\in[0,1]$, write $\xi_{0,k}(\theta)$, $k=1,2$, for the two possibly nonzero eigenvalues of
$\boldsymbol V^{1/2}\{\theta\boldsymbol v_1\boldsymbol v_1^\top+(1-\theta)\boldsymbol v_2\boldsymbol v_2^\top\}\boldsymbol V^{1/2}$.
Their estimated counterparts $\hat\xi_{0,k}(\theta)$ are obtained by replacing $\boldsymbol v_j$ with $\boldsymbol v_{j,n}$.
Define $\hat q_\alpha(\theta)$ as the upper $\alpha$-quantile of $\sum_{k=1}^2\hat\xi_{0,k}(\theta)\chi^2_{1,k}$.
The next theorem establishes asymptotic validity for fixed $\theta$ and, under the orthogonality condition, equivalence to the original test family.

\begin{theorem}[Validity and equivalence]\label{th:theta-reduction}
Under the common-error model and local sequences described above and Assumption~\ref{assump:regularity}, the following conclusions hold.
\begin{enumerate}
\item[(a)]
For any fixed $\theta\in[0,1]$, under $H_0$,
$$
T(\theta)\xrightarrow{d}\sum_{k=1}^2\xi_{0,k}(\theta)\chi^2_{1,k},
$$
and the test that rejects when $T(\theta)>\hat q_\alpha(\theta)$ has asymptotic significance level $\alpha$.
\item[(b)]
If, in addition, the orthogonality condition $\boldsymbol 1^\top\boldsymbol D\boldsymbol V^{-1}\boldsymbol D\boldsymbol\psi=0$ holds, then for any fixed $(t,\rho)\in(0,\infty)\times[0,1]$, there exists a population parameter $\theta(t,\rho)\in[0,1]$ such that, both under $H_0$ and under each fixed working local alternative,
$$
I\{T(t,\rho)>\hat q_\alpha(t,\rho)\}
-
I\{T(\theta(t,\rho))>\hat q_\alpha(\theta(t,\rho))\}
\xrightarrow{p}0.
$$
Moreover, for any fixed $t>0$, $\theta(t,\rho)$ spans $[0,1]$ as $\rho$ varies over $[0,1]$. Consequently, the two-parameter minimax problem is equivalent to the one-parameter minimax problem over $\theta_c\in[0,1]$.
\end{enumerate}
\end{theorem}

Theorem~\ref{th:theta-reduction} reduces the choice of candidate test to $\theta_c$ while the working alternatives remain indexed by $(t_a,\rho_a)$. The proof, the local-alternative limit, and the explicit mapping $\theta(t,\rho)$ are given in Section~\ref{supp-sec:theta-definition-validity} of the Supplementary Material. Let $\Psi_\alpha(\theta_c,t_a,\rho_a)$ denote the limiting weighted-average power of the reduced test under the working alternative $(t_a,\rho_a)$. Its risk relative to the corresponding oracle is
$$
R_\alpha(\theta_c,t_a,\rho_a)
=
\Psi_\alpha(\theta(t_a,\rho_a),t_a,\rho_a)
-
\Psi_\alpha(\theta_c,t_a,\rho_a).
$$
The worst-case loss on the pure common-shift boundary is nonincreasing in $\theta_c$, whereas that on the pure tail-contrast boundary is nondecreasing. Balancing these two losses gives the weight

\begin{equation}\label{eq:theta_star}
\theta^*=\frac{\boldsymbol\psi^\top\boldsymbol D\boldsymbol V^{-1}\boldsymbol D\boldsymbol\psi}{\boldsymbol1^\top\boldsymbol D\boldsymbol V^{-1}\boldsymbol D\boldsymbol1+\boldsymbol\psi^\top\boldsymbol D\boldsymbol V^{-1}\boldsymbol D\boldsymbol\psi}.
\end{equation}
The same choice also has a simple score interpretation: up to a common factor, the two quadratic forms in the denominator of \eqref{eq:theta_star} are the null variances of the two projected scores, and $\theta^*$ and $1-\theta^*$ are proportional to their reciprocals, respectively. Hence, the two squared projections receive equal weight after standardisation to unit null variance.

The next theorem establishes that this balancing weight is minimax over the full working family, with its worst-case risk determined by the two pure-effect boundaries.

\begin{theorem}[Closed-form minimax solution]\label{th:closed-form-minimax}
Suppose the orthogonality condition $\boldsymbol1^\top\boldsymbol D\boldsymbol V^{-1}\boldsymbol D\boldsymbol\psi=0$ holds. Then the weight $\theta^*$ in \eqref{eq:theta_star} satisfies
$$
\theta^*
\in
\arg\min_{\theta_c\in[0,1]}
\sup_{(t_a,\rho_a)\in(0,\infty)\times[0,1]}
R_\alpha(\theta_c,t_a,\rho_a).
$$
At $\theta^*$, the worst-case risk over the working alternative family equals the worst-case risk over the boundary values $\rho_a\in\{0,1\}$.
\end{theorem}

On a pure-effect boundary, the power loss arises because the oracle uses only the signal direction, whereas the test with weight $\theta^*$ uses both directions. Maximising this loss over signal strength gives the maximal boundary loss, which depends only on the significance level $\alpha$. Moving from the boundary into the interior, we increase the component that is absent at the boundary and reduce the other while keeping the oracle power fixed. Along this path, the power of the test with fixed weight $\theta^*$ cannot decrease, so its loss cannot increase. Hence every mixed alternative has power loss no larger than the maximal boundary loss. Theorem~\ref{supp-th:theta-closed-form-minimax} in Section~\ref{supp-sec:theta-closed-form-minimax} of the Supplementary Material establishes the full minimax result, with Lemma~\ref{supp-lem:two-component-weighted-chisq} providing the key weighted chi-square comparison.

\subsection{ Implementation and validity}\label{sec:implementation}
In practice, we use $\hat\theta^*$ obtained by replacing $\boldsymbol D$ with $\boldsymbol D_n$ in \eqref{eq:theta_star}, and reject the null hypothesis when $T(\hat\theta^*)>\hat q_\alpha(\hat\theta^*)$. Under Assumption~\ref{assump:regularity}, Proposition~\ref{supp-prop:theta-data-dependent-size} of the Supplementary Material establishes asymptotic significance level $\alpha$ for this test. Under the additional orthogonality condition, Theorem~\ref{supp-th:theta-data-dependent-minimax} shows that its population worst-case risk converges to the minimax value.

To satisfy the orthogonality condition at the population level on a symmetric quantile grid, we recommend first applying a rank-based inverse normal transformation (INT) to the residuals from a linear regression of $Y_i$ on $\boldsymbol Z_i$. Specifically, we map the residual ranks to the corresponding standard-normal quantiles, thereby preserving their rank information \citep{mccaw2020operating}. We then fit null quantile regressions of the transformed responses on $\boldsymbol Z_i$ and compute the rank scores and $T(\hat\theta^*)$ from these fits.

Residualisation and empirical ranking make the transformed responses dependent, so their rank-score limit requires a separate justification. Section~\ref{supp-sec:int-validity} of the Supplementary Material develops this theory under Assumption~\ref{supp-ass:int}, with Corollaries~\ref{supp-cor:int-score-limit} and~\ref{supp-cor:int-local-score-limit} establishing that the rank scores before and after INT are asymptotically equivalent under $H_0$ and under each specified fixed contiguous local alternative. Under the additional density-estimation conditions in Condition~\ref{supp-cond:int-kernel}, Theorem~\ref{supp-thm:int-null-validity} then proves that the test $T(\hat\theta^*)>\hat q_\alpha(\hat\theta^*)$ constructed from the transformed rank scores has asymptotic significance level $\alpha$.
After INT, the error-density estimates converge to standard normal density values, which satisfy the orthogonality condition on a symmetric quantile grid. Hence, the closed-form minimax weight $\theta^*$ applies to the working alternatives defined on the transformed analysis scale and is consistently estimated by $\hat\theta^*$, as described in Remark~\ref{supp-rem:int-working-gp-scale} of the Supplementary Material. 
The score equivalence also implies that, for both QRank and finite-grid CCT, applying INT does not change the asymptotic size or local power at a fixed significance level.

This simplified implementation of MOQRT is computationally efficient, as its primary cost lies in fitting the null quantile regression model, after which only basic matrix operations are required.
In the following simulation studies and data applications, MOQRT specifically refers to this simplified implementation. When the orthogonality condition is unavailable, the two-parameter minimax criterion can instead be approximated over compact candidate and alternative search regions. Section~\ref{supp-sec:truncated-minimax} of the Supplementary Material bounds the resulting risk approximation and establishes plug-in test validity under its stated uniqueness condition for the selected parameter.

\section{Simulation}\label{sec:sim}

The finite-sample study examines null calibration and how power changes as genetic effects vary from common shifts across quantiles to heterogeneous distributional effects. We compare MOQRT with four methods: QRank, the Cauchy combination test (CCT) applied to quantile-specific rank-score $p$-values, linear regression (LR), and QUAIL.
MOQRT and LR were applied to the INT-transformed residuals described above, whereas QRank, CCT, and QUAIL were applied to the original response. For all rank-score-based procedures (MOQRT, CCT, and QRank), we aggregate information across the five commonly used quantile levels $(0.1,0.25,0.5,0.75,0.9)$, as recommended by \citet{song2017qrank}. 
The common simulation design uses a sample size of $n=5{,}000$. For each individual $i$, we generate a scalar covariate $Z_i\sim\mathcal N(0,1)$ and use $\boldsymbol Z_i=(1,Z_i)^\top$ as the covariate vector defined in Section~\ref{sec:background}.
We generate a genotype $X_i\in\{0,1,2\}$ according to Hardy--Weinberg equilibrium, with genotype probabilities $\{(1-p)^2,2p(1-p),p^2\}$ for minor allele frequency (MAF) $p=0.2$.
\subsection{Type I error evaluation}\label{sec:sim_type1}

We first examine whether the null rejection rates of MOQRT remain close to their nominal levels across symmetric, heavy-tailed, and skewed error distributions. Under the global null of no genetic effect, we generate outcomes $Y_i=1+Z_i+\varepsilon_i$. The error terms $\varepsilon_i$ are i.i.d. and drawn from one of four distributions:
$\mathcal{N}(0,1)$, 
$t_3$, 
$\chi^2_5$, and the skew-normal distribution with the shape parameter $\lambda = 3$, denoted by $\mathcal{SN}(3)$.

Table~\ref{tab:type1_MOQRT} reports empirical rejection rates at significance levels $\alpha\in\{0.05,10^{-3},10^{-4},10^{-5},10^{-6},5\times10^{-8}\}$ based on $N_{\mathrm{rep}}=10^9$ Monte Carlo replicates. The rates are close to the nominal levels across the four error distributions, including at the genome-wide significance threshold. Additional type I error results at $n=500$ are provided in Section~\ref{supp-sec:supp_type1error} of the Supplementary Material.

\begin{table}[!ht]
\centering
\begin{tabular}{l lll lll}
\hline
Error distribution  & $\alpha=$0.05 & $\alpha=$0.001 & $\alpha=$1e-04 & $\alpha=$1e-05 & $\alpha=$1e-06 & $\alpha=$5e-08 \\ 
\hline
$\mathcal{N}(0,1)$  & 4.99e-02 & 9.97e-04 & 1.00e-04 & 1.02e-05 & 1.02e-06 & 5.10e-08 \\ 
$t_3$ & 4.99e-02 & 9.97e-04 & 9.97e-05 & 1.01e-05 & 1.04e-06 & 5.20e-08\\ 
$\chi^2_5$ & 5.00e-02 & 9.99e-04 & 1.01e-04 & 1.01e-05 & 1.08e-06 & 5.80e-08 \\ 
$\mathcal{SN}(3)$ & 4.99e-02 & 9.97e-04 & 1.01e-04 & 1.03e-05 & 1.04e-06 & 5.10e-08 \\ 
\hline 
\end{tabular}
\caption{Empirical type I error rates of MOQRT with $n=5{,}000$.}
\label{tab:type1_MOQRT}
\end{table}

\subsection{Power analysis}\label{sec:sim_power}

We next examine how the relative power of the five methods changes as the quantile effects move from a common location shift to a pure scale effect. We use a location-scale shift model to represent this change \citep{song2017qrank,wang2024genome}, generating $Y_i=1+Z_i+\beta X_i+(1+\gamma X_i)\varepsilon_i$, where the errors are i.i.d. and drawn from the families in Section~\ref{sec:sim_type1}. Under this model, the quantile effect at level $\tau$ is $\beta(\tau)=\beta+\gamma F_{\varepsilon}^{-1}(\tau)$, where $\beta$ represents the homogeneous location (mean-shifting) component, while $\gamma F_{\varepsilon}^{-1}(\tau)$ represents the heterogeneous scale (variance-modulating) component. We vary the effect size over $b\in\{0,0.02,\ldots,0.30\}$ and consider four configurations with different relative location and scale coefficients. \textbf{M1:} $\beta=b$ and $\gamma=0$ give a pure location effect. \textbf{M2:} $\beta=b$ and $\gamma=0.5b$ combine a location effect with a scale coefficient half as large. \textbf{M3:} $\beta=b$ and $\gamma=b$ give equal location and scale coefficients. \textbf{M4:} $\beta=0$ and $\gamma=b$ give a pure scale effect with no mean shift. For these power simulations, the $\chi^2_5$ and $\mathcal{SN}(3)$ errors are standardised to have mean zero and variance one. 

\begin{figure}[!htp]
    \centering
    \includegraphics[width=1\linewidth]{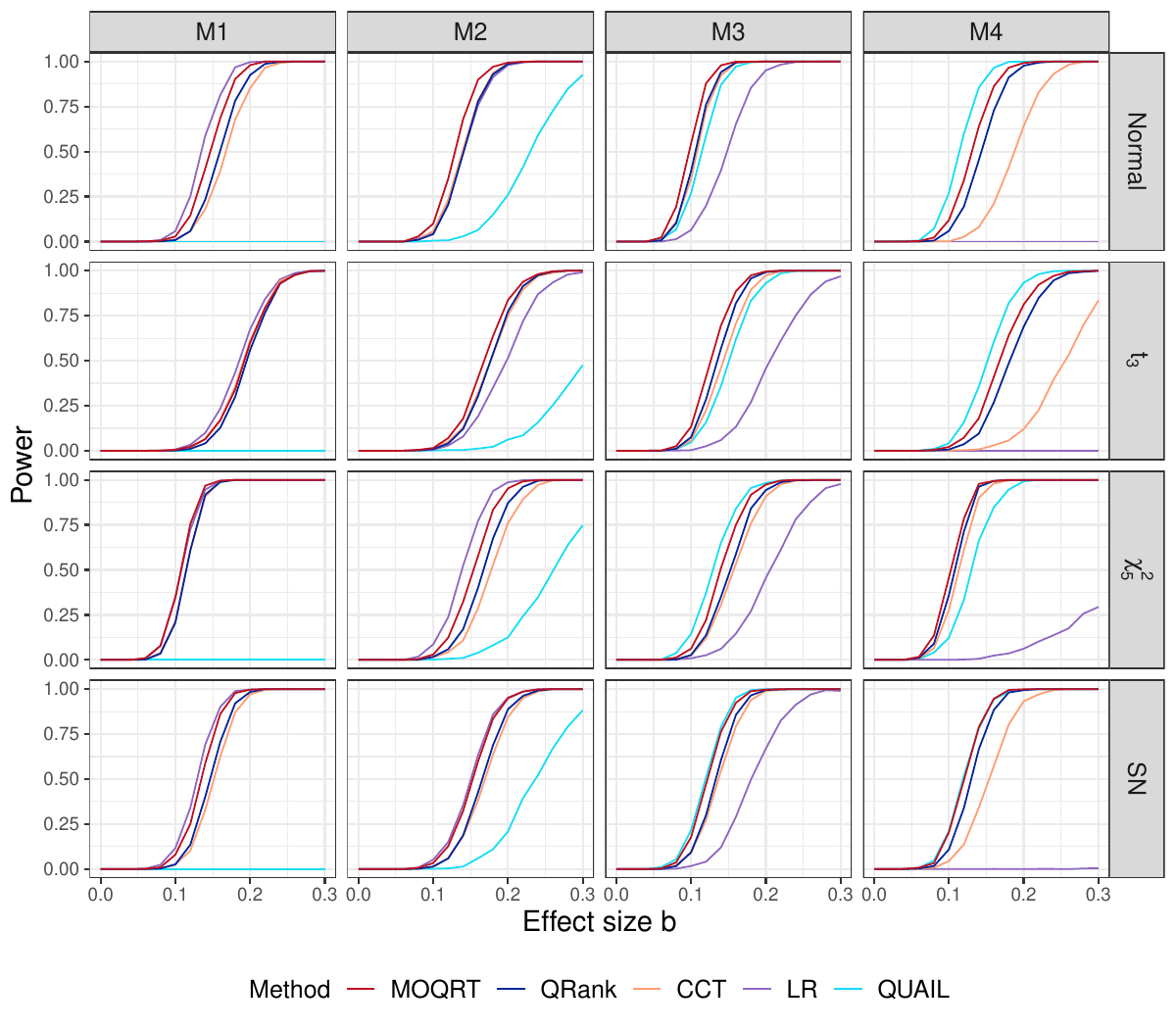}
    \caption{Power under location-scale alternatives at $\alpha=5\times10^{-8}$.
    Rows correspond to error distributions and columns to configurations M1--M4.}
    \label{fig:power_location_scale}
\end{figure}

Figure~\ref{fig:power_location_scale} presents power estimates from $1{,}000$ Monte Carlo replicates at $\alpha=5\times10^{-8}$, with columns corresponding to M1--M4 and rows to the four error distributions. MOQRT generally has power comparable to or higher than that of QRank and CCT across these settings. LR is especially effective for the pure location shifts in M1 and remains competitive in mixed location-scale settings, whereas QUAIL is most competitive when the scale component is prominent. The ranking also depends on the error distribution: for example, under $\chi^2_5$ errors, LR leads in M2, whereas MOQRT gains power more quickly than QUAIL in M4. Overall, these results illustrate MOQRT's sensitivity to both location and scale effects across symmetric, heavy-tailed, and skewed errors. Section~\ref{supp-sec:supp_power_nongaussian} of the Supplementary Material provides additional comparisons with Cauchy errors and symmetric and asymmetric two-component normal mixtures. Section~\ref{supp-sec:supp_power_gp} considers alternatives generated from the working basis.
\subsection{Power under additive and dominance effects}

Finally, we examine how relative power changes when a dominance effect accompanies an additive effect, using a genetic model that includes both components \citep{hivert2021estimation,palmer2023analysis}. Consider $Y_i = 1+Z_i+\beta^a X^a_i + \beta^d X^d_i + \varepsilon_i$, where the additive coding $X^a_i$ follows the same genotype coding as $X_i$, and the dominance coding $X^d_i$ takes values $-p/(1-p)$, 1 and $-(1-p)/p$ for $X^a_i$ equal to 0, 1 and 2, respectively, with $p=0.2$ denoting the MAF. With standard normal errors, we fix the dominance effect at $\beta^d=0.1$ or $0.25$ and vary the additive effect over $\beta^a\in\{0,0.01,\ldots,0.20\}$.

\begin{figure}[!htp]
    \centering
    \includegraphics[width=0.8\linewidth]{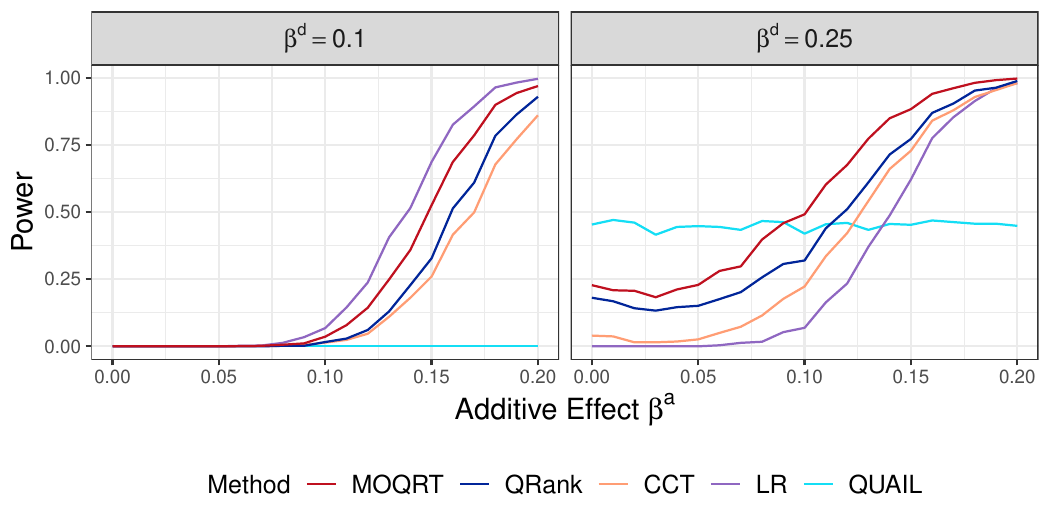}
    \caption{Power under additive-dominance alternatives at $\alpha=5\times10^{-8}$, with $\beta^d=0.1$ (left) and $\beta^d=0.25$ (right).}
    \label{fig:power_additive_dominance}
\end{figure}

Figure~\ref{fig:power_additive_dominance} shows the weaker and stronger dominance settings in the left and right panels, respectively. When $\beta^d=0.1$, LR has the greatest power as the additive effect increases. When $\beta^d=0.25$, QUAIL has substantial power even at small additive effects, but its power changes little as $\beta^a$ increases. In this stronger-dominance setting, MOQRT gains power with the additive effect and has the highest power over an intermediate range of $\beta^a$. MOQRT generally has higher power than QRank and CCT in both panels, illustrating its sensitivity across different combinations of additive and dominance effects.

\section{Application} \label{sec:app}

We used UK Biobank data to examine how differences in the associations detected by MOQRT, other quantile-based methods, and LR relate to estimated quantile-effect patterns.
We conducted GWAS of three metabolism-related traits: body mass index (BMI), low-density lipoprotein cholesterol (LDL), and high-density lipoprotein cholesterol (HDL).
Our analysis included 373{,}143 unrelated White British individuals with available genotype and phenotype data.
We examined common variants with MAF $>1\%$ and genotype missingness rates $<10\%$, adjusting for age, age squared, sex, and 40 principal components (PCs) of genetic variation.

We compared the results of MOQRT with those from QRank, CCT, and LR, where the quantile-based methods (MOQRT, QRank, and CCT) were implemented using five quantile levels $(\tau_1, \dots, \tau_5) = (0.1, 0.25, 0.5, 0.75, 0.9)$.
We did not include QUAIL in our comparative analysis, as results from \citet{wang2024genome} showed that the significant SNPs identified by QUAIL were almost entirely a subset of those detected by CCT.

\subsection{UK Biobank GWAS results}

\begin{figure}[!htp]
    \centering
    \includegraphics[width=0.95\linewidth]{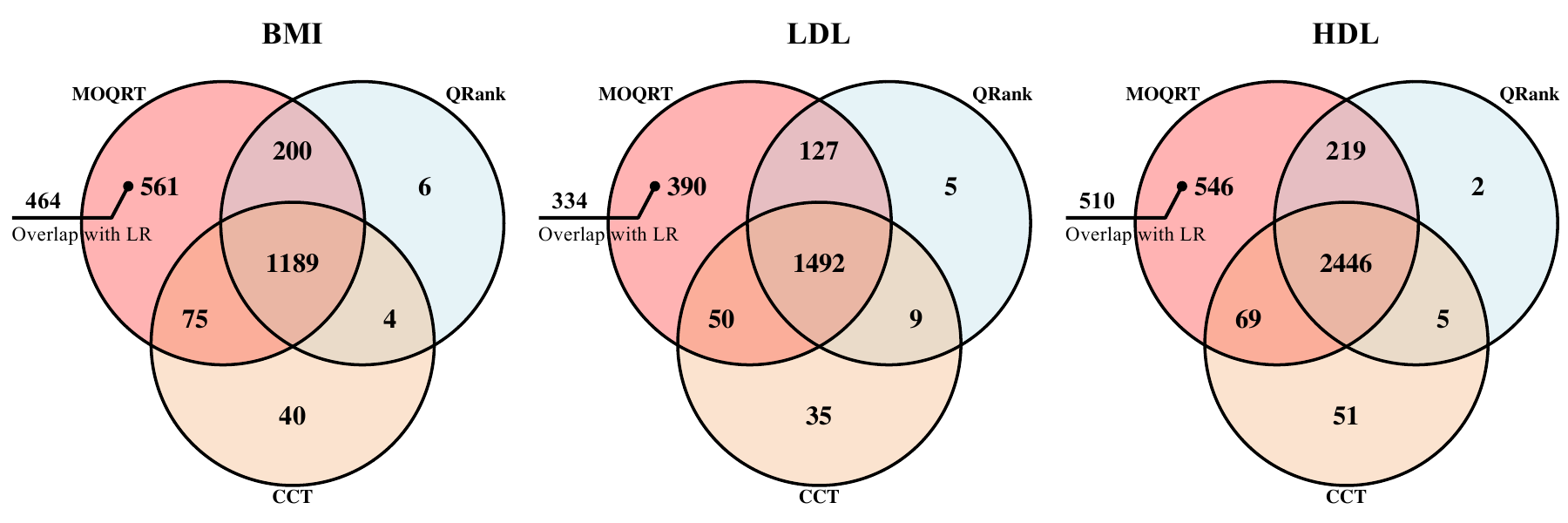}
    \caption{Significant SNPs detected by MOQRT, QRank, and CCT for BMI, LDL, and HDL ($p<5\times10^{-8}$). Left annotations count SNPs in the MOQRT-only region that are also detected by LR.}
    \label{fig:snp_overlap}
\end{figure}

Figure~\ref{fig:snp_overlap} summarises the overlap of significant SNP associations among the three quantile-based methods (MOQRT, QRank, and CCT) at the genome-wide threshold of $p < 5\times10^{-8}$. Across all three phenotypes, MOQRT identified the largest number of SNPs, whereas QRank and CCT yielded fewer associations. Most SNPs identified by MOQRT were also detected by both QRank and CCT, with additional SNPs detected by MOQRT but neither of these methods. Among these additional SNPs, the majority were also significant under LR in the same UK Biobank analysis. 
Additional analyses of other phenotypes, including triglycerides (TRIG), blood glucose (GLU), and systolic blood pressure (SBP), revealed similar results and are presented in Section~\ref{supp-sec:supp_additional_gwas} of the Supplementary Material.

\begin{figure}[!htp]
    \centering
    \includegraphics[width=0.95\linewidth]{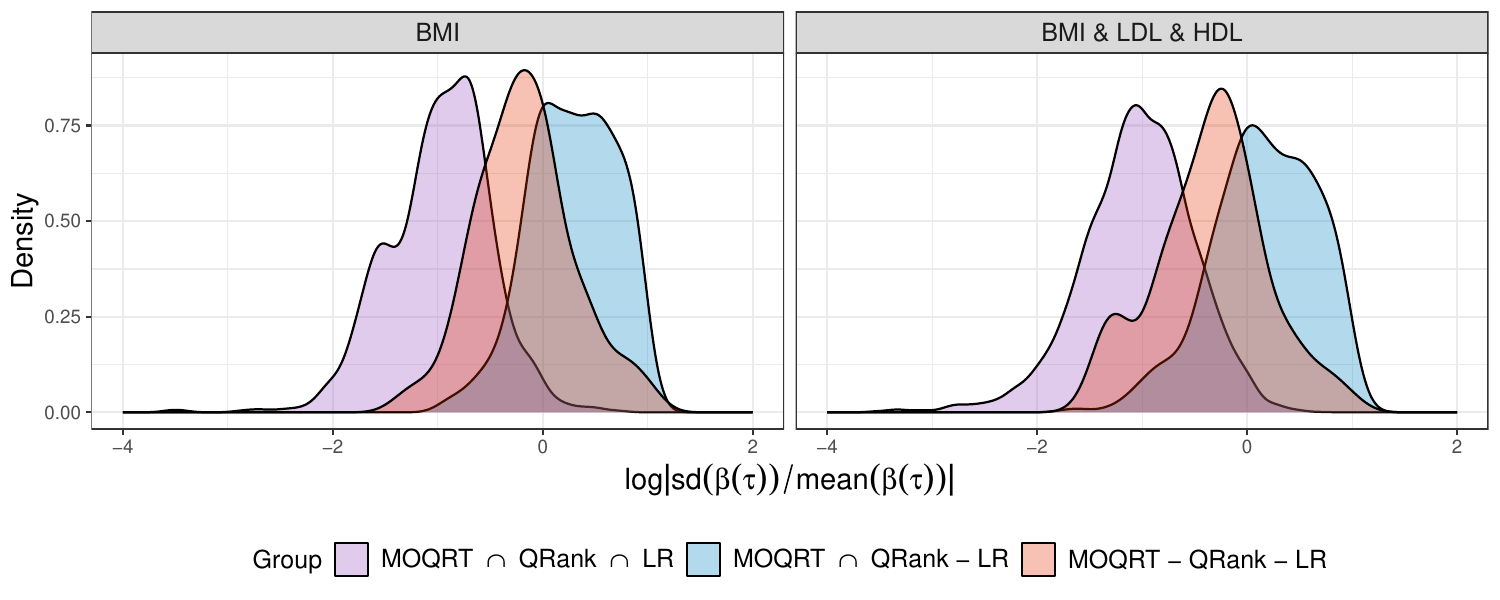}
    \caption{Densities of the descriptive heterogeneity measure for BMI associations (left) and associations pooled across BMI, LDL, and HDL (right).}
    \label{fig:effect_heterogeneity}
\end{figure}

To relate these detection results to effect patterns, we compared heterogeneity among SNP associations grouped by significance under MOQRT, QRank, and LR. Following \citet{wang2024genome}, we summarise heterogeneity for each SNP by the log-transformed ratio of the standard deviation to the absolute value of the mean of its five estimated quantile coefficients, $\hat{\beta}(\tau_1),\ldots,\hat{\beta}(\tau_5)$. Larger values indicate greater relative variation across quantiles. Figure~\ref{fig:effect_heterogeneity} presents the density of this descriptive measure for significant SNP--phenotype associations with BMI and for significant associations pooled across BMI, LDL, and HDL.

In both panels, SNPs identified by MOQRT and QRank but missed by LR (``MOQRT $\cap$ QRank - LR'') have higher values of the measure than SNPs identified by all three methods (``MOQRT $\cap$ QRank $\cap$ LR''). SNPs identified by MOQRT but not by QRank or LR (``MOQRT - QRank - LR'') show intermediate values. This ordering describes a range of estimated effect patterns among the MOQRT associations, from relatively homogeneous effects to stronger variation across quantiles. We also compared the empirical covariance of estimated quantile effects across discovered SNPs with that implied by the working kernel \eqref{eq:cov}. Detailed methodology and numerical results are provided in Section~\ref{supp-sec:empirical-kernel} of the Supplementary Material.

\subsection{Quantile-effect profiles of selected SNPs}

\begin{figure}[!htp]
    \centering
    \includegraphics[width=0.95\linewidth]{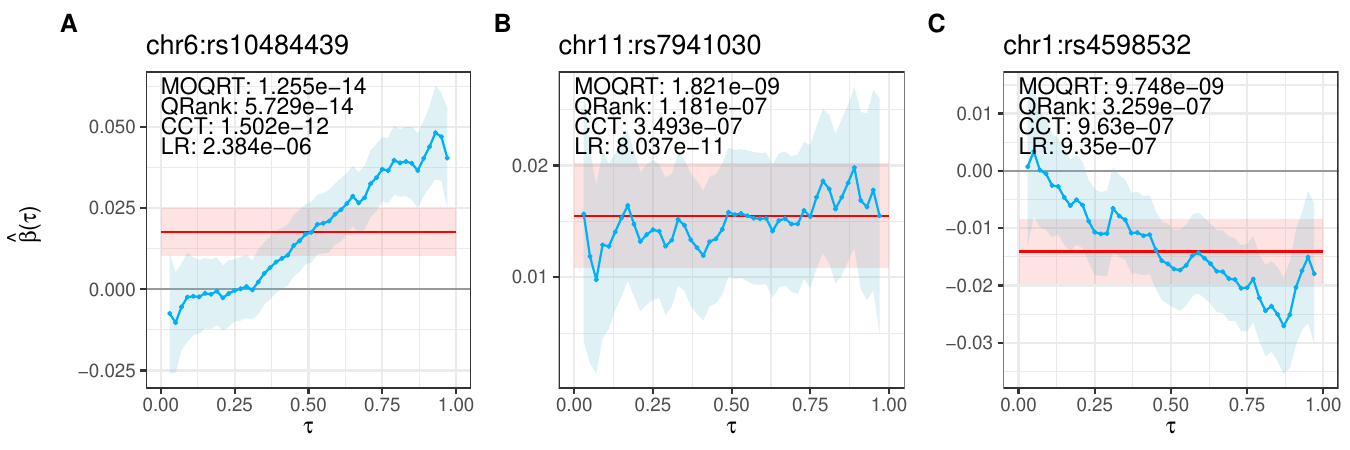}
\caption{Estimated quantile effects for BMI-associated SNPs rs10484439 (A), rs7941030 (B), and rs4598532 (C). Each panel reports $p$-values from MOQRT, QRank, CCT, and LR.}
    \label{fig:bmi_quantile_effects}

\end{figure}

To illustrate the effect profiles underlying the group-level comparisons, Figure~\ref{fig:bmi_quantile_effects} presents the estimated quantile coefficients of three BMI-associated SNPs selected from the discovery results.
In each panel, the blue line represents the estimates $\hat{\beta}(\tau)$ across $\tau \in \{0.03, 0.05, \ldots, 0.97\}$ with their pointwise 95\% Wald-type confidence intervals, while the red line displays the corresponding linear regression estimate and confidence interval.
For reference, the $p$-values from MOQRT, QRank, CCT, and LR are also reported.

Figure~\ref{fig:bmi_quantile_effects}A presents a SNP that is genome-wide significant under MOQRT, QRank, and CCT but not under LR. Its estimated quantile effects change sign between the lower and upper tails. Figure~\ref{fig:bmi_quantile_effects}B shows a SNP that is genome-wide significant under MOQRT and LR but not under QRank or CCT. Its estimated effect remains nearly constant in direction and magnitude across quantile levels. Figure~\ref{fig:bmi_quantile_effects}C presents a SNP for which only MOQRT reaches the genome-wide significance threshold among the four methods. Its estimated quantile effects show an overall decrease from lower to upper quantiles, giving a nonconstant profile with a more moderate level of heterogeneity than the crossing pattern in Figure~\ref{fig:bmi_quantile_effects}A. Together, the three examples illustrate how differences in estimated effect patterns accompany differences in significance across methods.

\section{Discussion} \label{sec:discussion}

MOQRT balances sensitivity to common shifts and tail contrasts when the strength and homogeneity of quantile effects are unknown. By minimising the worst-case asymptotic power loss over the working alternative family, it favours stable performance across effect patterns over optimality for any single pattern. Under the orthogonality condition, this rule weights the squares of the two score projections equally after each projection is standardised to unit null variance. The simulations and UK Biobank analyses illustrate the practical value of a test that is sensitive to both types of association patterns.

The closed-form simplification is established under the orthogonality condition, whose applicability depends on the quantile grid and error density. On a symmetric quantile grid, residual INT supports this condition under additional regularity conditions, with the working alternatives then interpreted on the transformed analysis scale. When orthogonality is unavailable, as may occur with asymmetric grids, the more general two-parameter formulation remains applicable. Under a uniqueness condition, the supplement further establishes validity and a controlled power-loss approximation for a bounded search in this general setting.

Future work could extend MOQRT to more complex quantile effects and multiple phenotypes. Extending the basis could represent nonmonotone effects or effects concentrated within particular quantile ranges, with the coefficient covariance specifying how these alternatives are weighted in power comparisons. Such extensions could improve sensitivity to the targeted alternatives, but may sacrifice power for effects well represented by the current basis and make minimax optimisation more demanding. Joint testing of multiple phenotypes could further extend MOQRT to pleiotropic associations \citep{solovieff2013pleiotropy} by aggregating their rank-score information. This would require specifying the joint alternative structure across both phenotypes and quantile levels. In its current form, MOQRT combines quantile evidence for a single quantitative trait within a specified working alternative family.

\section*{Acknowledgments}

This research has been conducted using the UK Biobank Resource under Application Number 207159.

\bibliographystyle{abbrvnat}
\bibliography{reference}

\end{document}